\documentclass[11pt]{article}
\pdfoutput=1
\usepackage{fullpage}
\usepackage{xcolor}
\usepackage{cite}
\usepackage{graphicx}
\usepackage{tensor}
\usepackage{amsmath}
\usepackage{amssymb}
\usepackage{subcaption}
\usepackage[utf8x]{inputenc} 
\title{}
\date{}

\def\beq{\begin{equation}}
\def\eeq{\end{equation}}
\allowdisplaybreaks

\begin{document}
\bibliographystyle{utphys}

\newcommand{\hel}{\eta} 
\renewcommand{\d}{\mathrm{d}}
\newcommand{\dd}{\hat{\mathrm{d}}}
\newcommand{\del}{\hat{\delta}}
\newcommand{\ket}[1]{| #1 \rangle}
\newcommand{\bra}[1]{\langle #1 |}

\newcommand{\be}{\begin{equation}}
\newcommand{\ee}{\end{equation}}
\newcommand\n[1]{\textcolor{red}{(#1)}} 
\newcommand{\diff}{\mathop{}\!\mathrm{d}}
\newcommand{\lb}{\left}
\newcommand{\rb}{\right}
\newcommand{\f}{\frac}
\newcommand{\pd}{\partial}
\newcommand{\tr}{\text{tr}}
\newcommand{\fdiff}{\mathcal{D}}
\newcommand{\im}{\text{im}}
\let\caron\v
\renewcommand{\v}{\mathbf}
\newcommand{\T}{\tensor}
\newcommand{\R}{\mathbb{R}}
\newcommand{\C}{\mathbb{C}}
\newcommand{\Z}{\mathbb{Z}}
\newcommand{\msbar}{\ensuremath{\overline{\text{MS}}}}
\newcommand{\DIS}{\ensuremath{\text{DIS}}}
\newcommand{\abar}{\ensuremath{\bar{\alpha}_S}}
\newcommand{\bb}{\ensuremath{\bar{\beta}_0}}
\newcommand{\rc}{\ensuremath{r_{\text{cut}}}}
\newcommand{\Nd}{\ensuremath{N_{\text{d.o.f.}}}}
\newcommand{\red}[1]{{\color{red} #1}}

\newcommand{\Ad}{\dot{A}}
\newcommand{\Bd}{\dot{B}}
\newcommand{\Cd}{\dot{C}}
\newcommand{\Dd}{\dot{D}}
\newcommand{\Ed}{\dot{E}}
\newcommand{\Fd}{\dot{F}}
\newcommand{\depsilon}{\epsilon}
\newcommand{\dsigma}{\bar{\sigma}}

\newcommand{\bphi}{\phi} 
\newcommand{\bB}{B} 
\newcommand{\bH}{H} 
\newcommand{\bsigma}{\sigma} 
\newcommand{\charge}{\tilde{c}} 
\newcommand{\ampA}{\mathcal{A}} 
\newcommand{\ampM}{\mathcal{M}} 

\titlepage

\vspace*{0.5cm}

\begin{center}
{\bf \Large New web mixing matrices from posets}

\vspace*{1cm} 
\textsc{Chris D. White\footnote{christopher.white@qmul.ac.uk}} \\

\vspace*{0.5cm} School of Physical and
Chemical Sciences,  Queen Mary University of London,\\ 327 Mile End
Road, London E1 4NS, UK\\

\end{center}

\vspace*{0.5cm}

\begin{abstract}
  Web mixing matrices are mathematical objects that entangle colour
  and kinematic degrees of freedom in QCD scattering amplitudes. They
  have a purely combinatorial definition, and are thus of
  interdisciplinary interest. Recently, there has been renewed
  interest in classifying the properties of web mixing matrices,
  including new computational tools for their calculation for fixed
  numbers of gluons. Motivated by this, we rekindle a known
  relationship between the combinatorics of partially ordered sets
  (posets), and web diagrams. We explicitly solve for a specific
  family of webs, including arbitrary numbers of gluons. Previous
  results are reproduced as checks.
\end{abstract}

\vspace*{0.5cm}

\section{Introduction}
\label{sec:intro}

The structure of scattering amplitudes in quantum field theory
continues to receive widespread attention (see
e.g. refs.~\cite{Henn:2014yza,Badger:2023eqz,Travaglini:2022uwo,White:2022wbr}
for recent reviews), due to the many applications in theoretical and
collider physics. A particular focus in QCD processes in recent years
has been the kinematic limit in which emitted gluon radiation is soft
(i.e. has low energy and momentum). Pure virtual contributions in this
limit are described by vacuum expectation values of Wilson line
operators~\cite{Polyakov:1980ca,Arefeva:1980zd,Dotsenko:1979wb,Brandt:1981kf,Korchemsky:1985xj,Korchemsky:1985xu,Korchemsky:1987wg},
which may then be resummed to all orders in perturbation theory. For
processes in which multiple coloured particles meet at a single hard
interaction vertex, the logarithm of the soft amplitude contains
special Feynman diagrams called {\it webs}. For the case of two Wilson
lines, such diagrams have long been known to have special topological
properties, and to contribute in the logarithm of the amplitude with
modified colour
factors~\cite{Gatheral:1983cz,Frenkel:1984pz,Sterman:1981jc}. For the
general multiparton case, however, the structure has been worked out
only more
recently~\cite{Mitov:2010rp,Laenen:2008gt,Gardi:2010rn,Gardi:2011wa,Gardi:2011yz,Gardi:2013ita,Falcioni:2014pka,Vladimirov:2014wga,Vladimirov:2015fea,Vladimirov:2016qkd,Vladimirov:2016dll,Vladimirov:2017ksc}
(see ref.~\cite{White:2015wha} for a review). It turns out that webs
are finite-dimensional sets of diagrams related by gluon permutations
on the Wilson lines. Each such diagram $D$ has a colour part $C(D)$
and a kinematic part ${\cal F}(D)$, and these are then entangled with
each other in the logarithm of the amplitude according to a {\it web
  mixing matrix} $R_{DE}$, such that the total contribution from a
single web (set of diagrams $W$) is
\begin{equation}
  {\cal W}=\sum_{D,E\in W} {\cal F}(D) R_{DE}\, C(E).
  \label{Wdef}
\end{equation}
As stressed in ref.~\cite{Gardi:2013ita}, one way to understand the
role of web mixing matrices is that they superpose colour factors of
individual diagrams in the logarithm of the amplitude to mimic colour
factors of fully connected gluon graphs. Indeed, this physical
insight, and the systematic book-keeping framework that webs provide,
have been put to good use in calculating Wilson line amplitudes (see
refs.~\cite{Korchemsky:1993hr,Korchemskaya:1996je,Korchemskaya:1994qp,Catani:1996vz,Catani:1998bh,Sterman:2002qn,Dixon:2008gr,Kidonakis:1998nf,Bonciani:2003nt,Dokshitzer:2005ig,Aybat:2006mz,Gardi:2009qi,Becher:2009cu,Becher:2009qa,Gardi:2009zv,Dixon:2009gx,Dixon:2009ur,DelDuca:2011xm,DelDuca:2011ae,Caron-Huot:2013fea,Ahrens:2012qz,Naculich:2013xa,Erdogan:2014gha,Gehrmann:2010ue,Agarwal:2021zft,Kidonakis:2009ev,Mitov:2009sv,Becher:2009kw,Beneke:2009rj,Czakon:2009zw,Ferroglia:2009ii,Chiu:2009mg,Mitov:2010xw,Gardi:2013saa,Falcioni:2014pka,Henn:2013fah,Almelid:2015jia,Gardi:2016ttq,Gardi:2026zxs,Gardi:2025ule}
for relevant Wilson calculations up to three-loop order for both
massive and massless Wilson lines, using a variety of
techniques). This already suggests that web mixing matrices are
essentially combinatorial in origin, and indeed this was firmly
established in ref.~\cite{Gardi:2011wa}, which provided a purely
mathematical definition. That in turn aroused the interest of pure
mathematicians~\cite{Dukes:2013wa,Dukes:2016ger,Dukes:2013gea}, who
offered useful generalisations of web mixing matrices, and also proved
interesting theorems regarding specific web families. A key
realisation of those works was the identification of web diagrams as
partially ordered sets (posets), which allows known combinatorics to
be used to pin down the structure of web mixing matrices, sometimes to
arbitrary order in perturbation theory. Such results, whilst only
available in special cases, offer tantalising glimpses into the
structure of perturbation theory, given that they provide all-order
properties in the {\it logarithm} of an amplitude. 

More recently, there has been a revival of interest in classifying web
mixing matrices, in an impressive series of
papers~\cite{Agarwal:2020nyc,Agarwal:2021him,Agarwal:2022wyk,Agarwal:2022xec,Mishra:2023acr,Agarwal:2023yos,Agarwal:2024srg,Danish:2025xyy}. Complete
results at four- and five-loop order have been obtained, and mixing
matrices for certain web families obtained to all orders in
perturbation theory. Substructures in the matrices have been
characterised, with new techniques for doing so. Furthermore,
ref.~\cite{Agarwal:2024srg} provides a general software package, that
can be used to efficiently generate the web mixing matrix for any web
at fixed order in perturbation theory. The generation of new examples
itself can be highly useful for spotting patterns, and formulating
subsequent conjectures or theorems.

Motivated by the above revival of interest in web mixing matrices, the
aim of this paper is to resurrect the poset methods of
ref.~\cite{Dukes:2013gea} (which were not further pursued at the
time), and to see if they can be used to explicitly solve for new web
mixing matrices. Indeed they can, and we concentrate on webs in which
a central pair of Wilson lines are connected by a single gluon, with
remaining gluons on each line connecting to distinct additional Wilson
lines. We will find that it is particularly straightforward to
identify the posets for such webs, and to formulate the counting
problem that leads to individual web mixing matrix elements. We call
such webs {\it hub webs}, where a ``hub'' corresponds to a special
pair of Wilson lines as described above. These concepts will become
clearer in what follows, as we will be able to introduce the relevant
web diagrams themselves.

Whilst a complete understanding of the amplitude also requires the
kinematic factors of web diagrams, our results are of interest in
themselves in that they show that it remains possible to elucidate
highly non-trivial structures in QCD perturbation theory using
combinatorial methods. Furthermore, they may be of interest to pure
mathematicians working in this area, who have themselves speculated on
interdisciplinary applications of the same
combinatorics~\cite{Dukes:2013wa,Dukes:2016ger}. 

The structure of our paper is as follows. In section~\ref{sec:review},
we review relevant details regarding webs and their relation to
posets. In section~\ref{sec:hub}, we introduce hub webs, and solve for
the web mixing matrix to all orders in perturbation theory. We discuss
our results and conclude in section~\ref{sec:conclude}.

\section{Webs and posets}
\label{sec:review}

\begin{figure}
  \begin{center}
    \scalebox{1.0}{\includegraphics{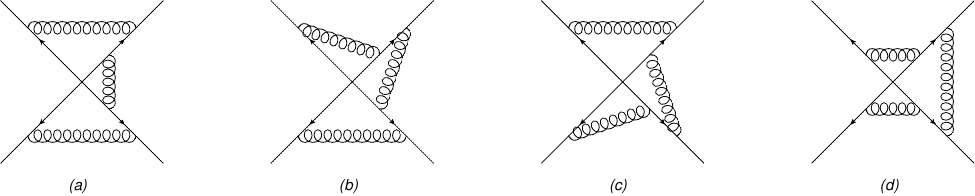}}
    \caption{(1,2,2,1) web containing four diagrams, obtained from permutations
      of the gluon attachments in (a).}
    \label{fig:web}
  \end{center}
\end{figure}

As discussed above, webs are a type of Feynman diagram that occur in
the logarithm of certain Wilson line amplitudes. Regardless of this
physical motivation, however, they may be introduced without requiring
any specialist physics knowledge. One first considers a number of
lines emanating from an origin, as shown in figure~\ref{fig:web}(a)
(i.e. in the physics context, these are Wilson lines emanating from a
hard interaction vertex). These lines can then be connected by gluons
(curly lines), and an example is shown also in
fig.~\ref{fig:web}(a). Given such a diagram, we may generate a whole
family of diagrams by permuting the attachments of the gluons on each
line. The set of diagrams is called a {\it (multi-parton) web} $W$,
and we depict in fig~\ref{fig:web}(b)--(d) the remaining diagrams in
the web to which the diagram of fig.~\ref{fig:web}(a)
belongs. According to convention, we would label this as a (1,2,2,1)
web, where the numbers denote the number of attachments on each line
(clockwise from top-left).

\begin{figure}
  \begin{center}
    \scalebox{0.8}{\includegraphics{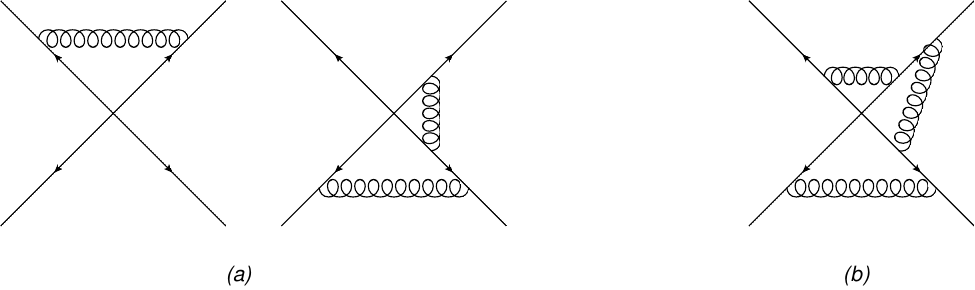}}
    \caption{Multiplication of the two subdiagrams in (a) (in the
      order shown) produces the diagram in (b), where one interprets
      multiplication by successively drawing the subdiagrams ordered
      outwards from the origin.}
    \label{fig:partition}
  \end{center}
\end{figure}

Given a web diagram, we may partition it into different {\it
  subdiagrams}, where the latter are taken to be subsets of gluons
from the original diagram. Put another way, a given partition $P_D$ of
a web diagram $D$ can be obtained by assigning different colours to
each gluon (from a palette of $N$ distinct colours), where gluons of
the same colour are taken to belong to the same subdiagram. Given the
subdiagrams in a given partition, we can form new diagrams by
``multiplying'' the subdiagrams together in different ways. Here, the
notion of multiplication is that one draws consecutive subdiagrams in
the partition as successively emanating from the origin. An example is
shown in fig.~\ref{fig:partition}(b).

\begin{figure}
  \begin{center}
    \scalebox{1.0}{\includegraphics{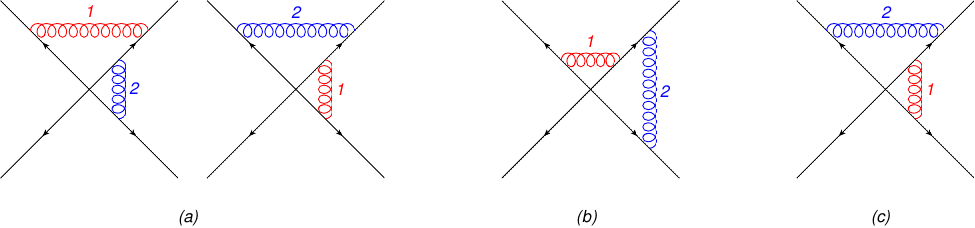}}
    \caption{(a) Two different colourings of a diagram from the
      (1,2,1) web. If one imposes a rule that gluons with different
      colours must be reordered so as to emanate sequentially from the
      origin, the first and second colourings in (a) yield diagrams
      (b) and (c) respectively.}
    \label{fig:colouring}
  \end{center}
\end{figure}

Now consider a source diagram $D$ and a target diagram $E$. In a given
partition $P_D$ of $D$, we can imagine multiplying the subdiagrams
together in all possible ways, some of which may reproduce the diagram
$E$. For example, the subdiagrams of fig.~\ref{fig:partition}(a) arise
from a particular partition of fig.~\ref{fig:web}(a). Multiplying them
as shown reproduces the diagram of
fig.~\ref{fig:web}(b). Reference~\cite{Gardi:2011wa} then introduced
the concept of an {\it overlap function}: for a given partition $P_D$
of a source diagram $D$, the overlap function $\langle E|P_D\rangle$
counts the total number of ways that one can obtain a target diagram
$E$ by multiplying the elements of $P_D$ in all possible ways (i.e. in
any order). With this definition, the web mixing matrix
appearing in eq.~(\ref{Wdef}) is given by
\begin{equation}
  R_{DE}=\sum_{P_D}\frac{(-1)^{n(P_D)-1}}{n(P_D)}\langle E|P_D\rangle.
  \label{RDEdef}
\end{equation}
Here the sum is over all partitions $P_D$ of the source diagram $D$,
each of which has $n(P_D)$ elements. The overlap function involving a
fixed partition $P_D$ explicitly appears, and it is convenient for what
follows to rewrite this formula in terms of a slightly different
quantity. First, let $k\equiv n(P_D)$ denote the number of elements in
partition $P_D$, and $m$ be the total number of gluons in the
web. Then one may write the sum over partitions as
\begin{equation}
  \sum_{P_D}=\sum_{k=1}^m \sum_{\substack{P_D,\\ n(P_D)=k}}.
  \label{sumPD}
\end{equation}
In words: summing over all partitions is equivalent to summing over
all sizes of partition, with a second sum over all partitions of given
size. Equation~(\ref{RDEdef}) then becomes
\begin{equation}
  R_{DE}=\sum_{k=1}^m \frac{(-1)^{k-1}}{k}A_k(D,E),\quad
  A_k(D,E)=\sum_{\substack{P_D,\\ n(P_D)=k}} \langle E|P_D\rangle.  
  \label{RDEdef2}
\end{equation}
There is a natural way to think about $A_k(D,E)$, that brings
eq.~(\ref{RDEdef2}) closer to standard counting problems in
enumerative combinatorics (see
e.g. refs.~\cite{stanley2012enumerative1,stanley1999enumerative2} for
a comprehensive resource). As already remarked above, a partition
$P_D$ with $k$ elements is obtained by colouring the gluons, and
regarding gluons with the same colour as being part of the same
subdiagram. Let us denote individual gluons by indices $i$ etc., and
let $f(i)$ correspond to the assigned colour of gluon $i$~\footnote{To
make contact with combinatorics literature, we are here using the word
{\it colour} to correspond to what is called {\it replica number} in
ref.~\cite{Gardi:2010rn}. This has the unfortunate consequence that it
creates confusion with the so-called colour charge of QCD. Given we
have no subsequent need to refer to the latter, we hope that there is
no confusion going forwards.}. Then, a given ordered multiplication of
partition elements -- which have to emanate sequentially outwards from
the origin -- corresponds to an assignment of colours for each gluon,
but where the gluons must be rearranged so that the colour values
$f(i)$ are strictly increasing as one moves further from the
origin. An example is shown in fig.~\ref{fig:colouring}(a), which
shows two different colourings of a diagram from the (1,2,1) web. Each
has two distinct colours, which we can label 1 and 2 (and have also
shown as red and blue respectively). Then, the rule that gluons must
be rearranged so that colour increases from the origin means that the
first and second colourings yield the diagrams shown in
fig.~\ref{fig:colouring}(b) and (c) respectively. Given that
$A_k(D,E)$ involves a sum over all products of elements of partitions
$P_D$ of size $k$ that reconstruct diagram $E$, and each individual
ordering of partition elements constitutes a single colouring, it
follows that $A_k(D,E)$ counts the number of colourings of diagram $D$
with $k$ colours, such that diagram $E$ is reconstructed. This
interpretation will prove crucial in the following section, where we
consider explicit web mixing matrices.

\begin{figure}
  \begin{center}
    \scalebox{0.6}{\includegraphics{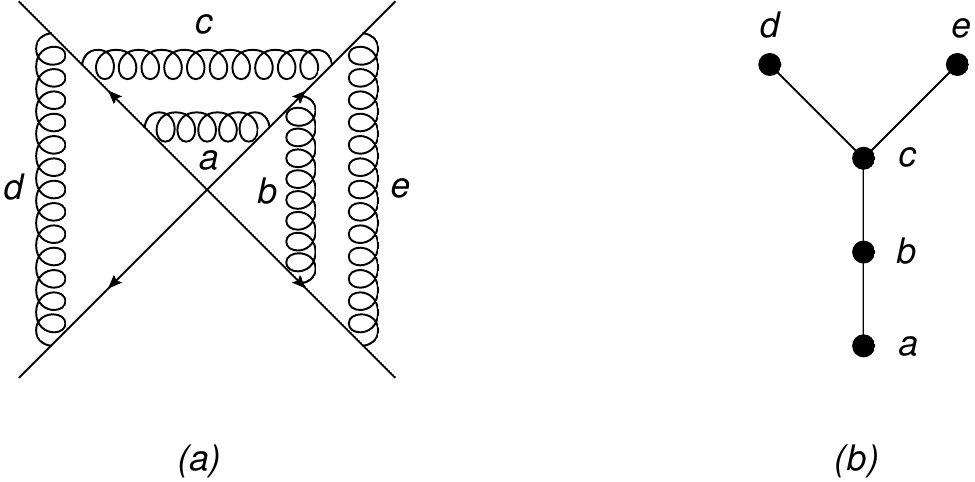}}
    \caption{(a) Example web diagram in which gluons must be shrunk to
      the origin in particular orders; (b) Hasse diagram for the poset
      corresponding to the diagram in (a).}
    \label{fig:hasse}
  \end{center}
\end{figure}

In what follows, we will also need the known relationship between web
diagrams and partially ordered sets (posets). The latter can be
defined as follows: a poset is a set of elements $X=\{a,b,\ldots c\}$
imbued with an ordering operation $\leq$ that is {\it reflexive} ($x\leq
x\,\forall\, x\in X$), antisymmetric ($x\leq y$ and $y\leq x$ implies $x=y$)
and transitive ($x\leq y$ and $y\leq z$ implies $x\leq z$). That this structure
is realised by a given web diagram $D$ can be seen by first
associating individual gluons with the elements of the set $X$. Then,
given two gluons $i$ and $j$, one identifies $i < j$ if $j$ cannot be
shrunk to the origin before $i$. As an example, we may consider the
diagram of fig.~\ref{fig:hasse}(a). It is impossible to shrink gluon
$b$ to the origin without encountering gluon $a$. Thus, we must have
$a< b$. Likewise, we have $b< c$, $c< d$ and $c< e$. There is no
direct ordering, however, between $d$ and $e$: once $a$, $b$ and $c$
have been shrunk, one can shrink either $d$ or $e$ to the origin,
independently from each other. It is this lack of ordering between all
elements that makes $X=\{a,b,c,d,e\}$ a {\it partially} ordered set. A
given poset can be drawn using a {\it Hasse diagram}. For our
purposes, this means that we draw the individual gluons as vertices,
and then draw a line between two vertices $a$ and $b$ if $a< b$, where
$b$ will be drawn higher than $a$ to indicate the direction of the
ordering. The Hasse diagram corresponding to fig.~\ref{fig:hasse}(a)
is shown in fig.~\ref{fig:hasse}(b), having been obtained with the
above rules. Each diagram $D$ in a given web $W$ corresponds to a
distinct Hasse diagram in general. Furthermore, colourings of a web
diagram, in the above sense, correspond to colourings of the vertices
of the corresponding Hasse diagram. Equation~(\ref{RDEdef2}) then
tells us that the subject of finding web mixing matrices amounts to
the study of colourings of posets, which is a standard combinatorial
problem~\cite{stanley2012enumerative1,stanley1999enumerative2}.

\section{Hub webs and their mixing matrices}
\label{sec:hub}

\begin{figure}
  \begin{center}
    \scalebox{0.8}{\includegraphics{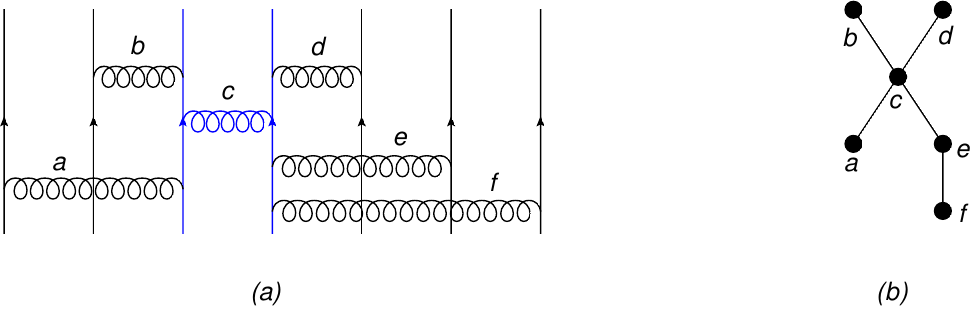}}
    \caption{(a) Example diagram from a {\it hub web}, in which the central Wilson lines (the ``hub'', shown in blue for clarity) are connected by a single gluon. Further gluons emanate outwards from the hub to distinct Wilson lines; (b) Hasse diagram for the diagram in part (a).}
    \label{fig:hub}
  \end{center}
\end{figure}

In the previous section, we have reviewed the definition of web mixing
matrices and their relationship to posets, and also introduced a new
way to think about the combinatorial formula for web mixing matrix
elements, eq.~(\ref{RDEdef2}). Let us now proceed to solve explicitly
for web mixing matrices for a certain web family, exemplified by
fig.~\ref{fig:hub}(a). This contains two central Wilson lines,
connected by a single gluon. Either side of the connecting gluon on
each line, there are further gluons, each of which connects to
distinct Wilson lines as shown. Note that, in order not to clutter the
diagram, we have used an alternative way to draw web diagrams
introduced in refs.~\cite{Dukes:2016ger,Dukes:2013gea,Dukes:2013wa},
whereby the Wilson lines are shown parallel, and it is implicitly
understood that they are connected by a common vertex at the bottom of
the diagram. We will refer to the central two Wilson lines as a {\it
  hub}, and thus call such webs {\it hub webs}. In the above notation
denoting attachments on particular lines, the diagram of
fig.~\ref{fig:hub}(a) forms part of a $(1,1,3,4,1,1,1)$ web. More
generally, hub webs will have a structure $(1,1,\ldots
1,n_1+1,n_2+1,1,\ldots 1)$, where $n_1, n_2\geq 1$ are the total
number of gluon attachments on the first and second lines of the hub
respectively, in addition to the connecting gluon. We may further note
that the web of fig.~\ref{fig:web} is in fact particularly a simple
example of a hub web. An explicit web mixing matrix for this general
family has not been previously considered, although we will comment on
available cross-checks with the existing literature in what follows.

\begin{figure}
  \begin{center}
    \scalebox{0.6}{\includegraphics{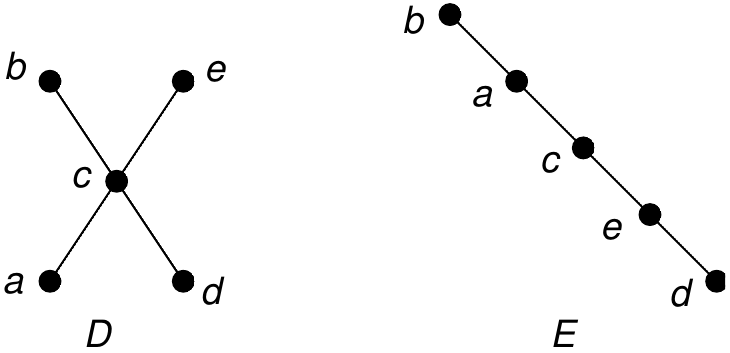}}
    \caption{Example Hasse diagrams for a source diagram $D$ and
      target diagram $E$ chosen from a given hub web.}
    \label{fig:posetDE}
  \end{center}
\end{figure}

Generalising from the example of fig.~\ref{fig:hub}, Hasse diagrams
for arbitrary hub web diagrams have a special form. They consist of
two chains of vertices which are linked together at a particular
vertex representing the connecting hub gluon (e.g. the blue gluon in
fig.~\ref{fig:hub}(a)). This then allows one to systematically determine
conditions for a colouring of the poset for a source diagram $D$ to
reproduce the poset for a target diagram $E$. We will use the notation
(introduced above) that $1\leq f(a)\leq N$ denotes a colouring of
gluon $a$, chosen from a palette of $N$ colours. Then we may consider
a particular line in the target poset for $E$ linking two gluons $a$
and $b$ where, for the sake of argument, $a<b$ (i.e. $a$ lies closer
to the origin than $b$). If the source poset for $D$ also has $a<b$,
then we may colour the gluons $a$ and $b$ with increasing colours, or
with the same colour, given that their order is preserved in both
cases. If, however, we have $b<a$ in the source, then we must give $b$
a lower colour than $a$, so that it gets reordered to form the correct
target diagram. To summarise, we have $f(a)\leq f(b)$ if $a<b$ in the
source, and $f(a)<f(b)$ otherwise. Applying this argument to {\it all}
lines in the target poset, we get a system of inequalities, whose
number of solutions corresponds to all possible ways of colouring $D$
to reconstruct $E$. As an example, let us consider the source poset
$D$ in fig.~\ref{fig:posetDE}, and its corresponding target poset
$E$. To reproduce $E$, we must make sure the colours are ordered as we
go up the Hasse diagram. Comparing the ordering of vertices on each
line with the poset diagram for $D$ and applying the above rule, we
obtain
\begin{equation}
  f(d)\leq f(e) < f(c) < f(a)\leq f(b),\quad f(i)\in\{1,\ldots N\}\forall i.
  \label{finequal}
\end{equation}
Note that any set of inequalities thus obtained will consist of a
certain number of strict orderings ($f(i)<f(j)$ for some $i$ and $j$),
and weak orderings ($f(i)\leq f(j)$).

Having now established that a given source $D$ and target $E$ give
rise to a series of inequalities, let us now see how to count the
number of solutions, where we return to the general case. First, let
us fix the colour index $f(c)$ of the connecting gluon $c$. Then, let
us consider line $i\in\{1,2\}$ of the hub, and let $p_i$ be the number
of gluons {\it before} the connecting gluon $c$ in $E$, such that
there are $n_i-p_i$ gluons after it (recalling from above that $n_i$
is the number of additional gluons on line $i$ of the hub). Now let us
fix the colour $t=f(c)$ of the connecting gluon in the target diagram
$E$. Gluons $x$ which are below $c$ can then have colours
$f(x)\in\{1,\ldots,t\}$. However, for every strict inequality of the
form ($f(x)<f(y)$) below $c$, we are forced to choose a colour $f(x)$
that is distinct from $f(y)$. It follows that, after satisfying all
$d_i^-$ strict inequalities, the remaining colours must be weakly
increasing, and chosen from the range $\{1,\ldots,t-d_i^-\}$. The
number of weakly increasing sequences of length $p$ from $M$ colours
is given by the binomial coefficient
\begin{displaymath}
  \binom{M+p-1}{p}.
\end{displaymath}
Hence, the total number of colourings below the connecting gluon $c$
on line $i$ of the hub is (setting $M=t-d_i^-$, $p=p_i$)
\begin{equation}
  L_i(t)=\binom{t+p_i-1-d_i^-}{p_i}.
  \label{Lidef}
\end{equation}
A similar argument above the connecting gluon on line $i$ yields the
number of consistent ``upper segment'' colourings
\begin{equation}
  U_i(t,N)=\binom{N-t+n_i-p_i-d_i^+}{n_i-p_i},
  \label{Uidef}
\end{equation}
where $N$ is the total number of colours. Hence, the total number of
possible colourings of $D$ that reconstruct $E$ (i.e. satisfy all
necessary inequalities) is
\begin{displaymath}
  L_1(t)U_1(t,N)L_2(t)U_2(t,N).
\end{displaymath}
This is still for a fixed colour $t$ of the connecting gluon. The
total number of possible colourings is then given by summing over all
values of $t$:
\begin{equation}
  F_{DE}(N)=\sum_{t=1}^N \prod_{i=1}^2 \binom{t+p_i-1-d_i^-}{p_i}
  \binom{N-t+n_i-p_i-d_i^+}{n_i-p_i}.
  \label{FDEres}
\end{equation}
To relate this to the web mixing matrix, we can first write it in
terms of the quantity $A_k(D,E)$ of eq.~(\ref{RDEdef2}), that we saw
corresponds to the total number of eligible colourings of the source
graph with $k$ colours. It follows that the total number of colourings
using any of the $N$ colours is
\begin{equation}
  F_{DE}(N)=\sum_{k=1}^m A_k(D,E)\binom{N}{k},
  \label{FDE2}
\end{equation}
where $m$, as above, is the total number of gluons in the web. That
is, the total number of possible colourings that reconstruct $E$ is a
sum over terms in which the total number of colourings with $k$
colours is multiplied by the number of ways of choosing $k$ colours
from $N$. Using
\begin{equation}
  \binom{N}{k}\Big|_{{\cal O}(N)}=\frac{(-1)^{k-1}}{k},
  \label{binomN}
\end{equation}
then eqs.~(\ref{RDEdef2}, \ref{FDE2}) imply
\begin{equation}
  R_{DE}=F_{DE}(N)\Big|_{{\cal O}(N)}
  =\sum_{t=1}^N \prod_{i=1}^2 \binom{t+p_i-1-d_i^-}{p_i}
  \binom{N-t+n_i-p_i-d_i^+}{n_i-p_i}\Big|_{{\cal O}(N)}.
  \label{RDEres}
\end{equation}
This is an explicit solution for the web mixing matrix elements, in
terms of properties that characterise the overall web $\{n_i\}$, the
target diagram $\{p_i\}$, and its relationship to the source
$\{d_i^-,d_i^+\}$. The expression looks cumbersome in general,
although reduces considerably in certain special cases. In particular,
one may consider target diagrams $E$ in which the connecting gluon
$c$ is the uppermost gluon on the first line of the hub, and the
lowermost gluon on the second. Denoting the additional gluons on the
first and second lines by $\{a_i\}$ and $\{b_i\}$ respectively, the
first and second lines have attachments $(a_1,a_2,\ldots
a_{n_1},c)$ and $(c,b_1,b_2,\ldots b_{n_2})$ respectively. The poset
for this target diagram consists of a single long chain (analogous to
the diagram $E$ in fig.~\ref{fig:posetDE}) with gluon orderings
\begin{equation}
  a_1 < \ldots < a_{n_1} < c < b_1<\ldots < b_{n_2}.
  \label{abordering}
\end{equation}
The associated colourings of a source diagram $D$ that reproduce this
target may involve strict or weak inequalities for each gluon. Let
$d_1$ and $d_2$ be the number of strict orderings on the first and
second hub lines respectively. Then eq.~(\ref{FDEres}) becomes
\begin{equation}
  F_{DE}=\sum_{t=1}^N \binom{t+n_1-1-d_1}{n_1}\binom{N-t+n_2-d_2}{n_2},
  \label{FDEcomp1}
\end{equation}
where we have used the fact that all gluons on line 1 are before the
connecting gluon $(p_1=n_1)$, and similarly $p_2=0$. Furthermore, all
strict inequalities on line 1 are before the connecting gluon, so that
$d_1^-=d_1$ and $d_1^+=0$. Similarly, $d_2^-=0$ and
$d_2^+=d_2$. Noting that the remaining binomial coefficients in
eq.~(\ref{FDEcomp1}) are only non-zero for $d_1+1\leq t\leq N-d_2$, we
may introduce
\begin{equation}
  u=t-d_1-1,\quad Q=N-d_1-d_2-1,
  \label{uQdef}
\end{equation}
so that eq.~(\ref{FDEcomp1}) becomes
\begin{equation}
  F_{DE}=\sum_{u=0}^Q \binom{u+n_1}{n_1}\binom{Q-u+n_2}{n_2}=
  \binom{Q+n_1+n_2+1}{n_1+n_2+1},
  \label{FDEcomp2}
\end{equation}
where we have used one of the Vandermonde identities for binomial
coefficients:
\begin{equation}
  \sum_{j=0}^k\binom{m}{j}\binom{n-m}{k-j}=\binom{n}{k},
  \quad \sum_{q=0}^n \binom{q}{j}\binom{n-q}{k-j}=\binom{n+1}{k+1}.
  \label{vandermonde}
\end{equation}
Finally, reintroducing $m=n_1+n_2+1$ as the total number of gluons,
one has
\begin{equation}
  F_{DE}=\binom{N+m-1-d}{m},
  \label{FDEcomp3} 
\end{equation}
where $d=d_1+d_2$ is the total number of strict colour orderings in
the full chain of eq.~(\ref{abordering}). The corresponding web mixing
matrix element requires the ${\cal O}(N)$ part of
eq.~(\ref{FDEcomp3}), for which one may use the helpful identity
\begin{equation}
  \binom{N+x-r}{x}=\frac{(-1)^{r-1}}{x\binom{x-1}{r-1}},\quad 1\leq r\leq x,
  \label{binomid}
\end{equation}
as follows from expanding the binomial coefficients in terms of
factorials.  One then finds
\begin{equation}
  R_{DE}=\frac{(-1)^d}{m\binom{m-1}{d}}.
  \label{RDEspecial}
\end{equation}
Note that this result is valid for {\it any} source diagram $D$ that
reconstructs the special target $E$, where the value of $d$ will be
different for different sources. It thus gives us an entire column of
the web mixing matrix. Furthermore, a very similar formula has
appeared before in the web literature~\cite{Dukes:2013gea}, for one
column of the web mixing matrix for the (1,2,2,\ldots,2,1) web. In the
latter case, the relevant column's target diagram is also a chain
poset, hence the similar combinatorics.

Returning to the general case, it is possible to evaluate the sum over
$t$ in eq.~(\ref{RDEres}), and extract the ${\cal O}(N)$ piece, to
give an alternative sum over (inverse) binomial coefficients:
\begin{align}
  R_{DE}=\sum_{j_1=0}^{{\rm min}(n_1-p_1,d_1)}\sum_{j_2=0}^{{\rm min}
    (n_2-p_2,d_2)}\frac{(-1)^{d_1^-+d_2^-+j_1+j_2}\binom{d_1}{j_1}
    \binom{n_1-j_1}{p_1}\binom{d_2}{j_2}\binom{n_2-j_2}{p_2}}
  {(m-j_1-j_2)\binom{m-1-j_1-j_2}{p_1-d_1^-+n_2-j_2-p_2+d_2^-}},
  \label{RDEresfinal}
\end{align}
where we have again used $d_i=d_i^-+d_i^+$. We prove this result in
appendix~\ref{app:hubderiv}, and note that upon first glance, one may
question the logic of replacing eq.~(\ref{RDEres}) with an expression
involving two sums, and an apparently complex dependence on the
summation indices $\{j_i\}$. However, there is a conceptual advantage
in having eliminated the connecting gluon colour $t$ (whose sum goes
from 1 to $N$), and having explicitly extracted the ${\cal O}(N)$
contribution needed for the web mixing matrix. As such,
eq.~(\ref{RDEresfinal}) is directly in terms of diagram parameters. It
also simplifies in certain cases, such as for diagonal elements
$R_{DD}$. In that case, $d_i^-=d_i^+=d_i=0$, and only the $j_i=0$
terms survive in eq.~(\ref{RDEresfinal}). One thus finds
\begin{equation}
  R_{DD}=\frac{\binom{n_1}{p_1}\binom{n_2}{p_2}}{m\binom{m-1}{p_1+n_2-p_2}},
  \label{RDD}
\end{equation}
which is decidedly more elegant. 

\begin{figure}
  \begin{center}
    \scalebox{0.8}{\includegraphics{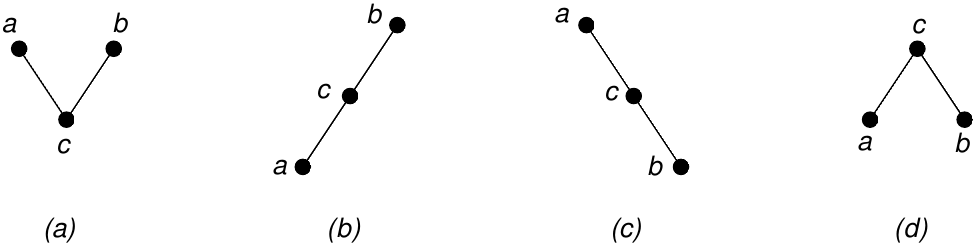}}
    \caption{Hasse diagrams for the (1,2,2,1) web of
      fig.~\ref{fig:web}, where $a$, $c$ and $b$ denote the upper,
    right-hand and lower gluons respectively.}
    \label{fig:1221}
  \end{center}
\end{figure}

A check of the above results is to see if they reproduce the known
mixing matrix for the $(1,2,2,1)$ web of fig.~\ref{fig:web}, whose
corresponding Hasse diagrams are shown in fig.~\ref{fig:1221}, and
where the upper-right and lower-right lines can be taken to be the
first and second lines of the hub respectively. First, we may fill in
the column corresponding to having (b) as the target diagram $E$. To
get this from diagram (a), we must reorder $a$ and $c$, leading to the
colour assignment inequalities
\begin{equation}
  f(a)<f(c)\leq f(b),
  \label{fdiaga}
\end{equation}
thus implying $d=1$ (i.e. one strict inequality) in
eq.~(\ref{RDEspecial}). Carrying out similar arguments for (b), (c)
and (d) gives $d=0,2,1$ respectively. Thus, using
eq.~(\ref{RDEspecial}), the corresponding column of the web mixing
matrix has entries $(-1/6,1/3,1/3,-1/6)$. A similar result is found
for target diagram (c). We may next fill in the remaining diagonal
entries from eq.~(\ref{RDD}), and one finds
\begin{equation}
  R_{aa}=\frac{\binom{1}{0}\binom{1}{0}}{3\binom{2}{1}}=\frac16.
  \label{Raa}
\end{equation}
Similarly, one finds $R_{dd}=1/6$. The remaining elements are
off-diagonal, and involve either (a) or (d) as target diagrams. As an
example of how to apply eq.~(\ref{RDEresfinal}), we may consider
$R_{ba}$. In this case, the target diagram has $p_1=p_2=0$ and hence
$d_1^-=d_2^-=0$. Considering the relative ordering of vertices in (a)
and (b) imposes the requirements
\begin{equation}
  f(c)<f(a), \quad f(c)\leq f(b),
  \label{Rabineq}
\end{equation}
from lines $1$ and $2$ of the hub respectively, in turn implying
$d_1^+=1$, $d_2^+=0$, and hence $d_1=1$, $d_2=0$. Then
eq.~(\ref{RDEresfinal}) reduces to
\begin{equation}
  R_{ba}=\sum_{j_1=0}^1 \frac{(-1)^{j_1}\binom{1}{j_1}}
  {(3-j_1)\binom{2-j_1}{1}}=\frac{1}{6}-\frac12=-\frac13.
  \label{Rbares}
\end{equation}
Checking all other components, we find agreement with the known mixing
matrix reported in e.g. ref.~\cite{Dukes:2013gea}. 

\begin{figure}
  \begin{center}
    \scalebox{0.6}{\includegraphics{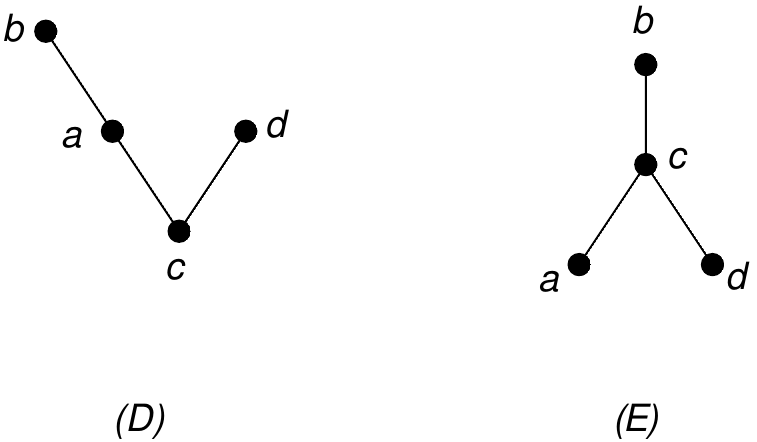}}
    \caption{Hasse diagrams for a particular source $D$ and target $E$
      in the (1,1,3,2,1) web analysed in
      ref.~\cite{Agarwal:2020nyc}. We note that these diagrams are
      referred to as $C_4$ and $C_1$ in that reference respectively,
      and the corresponding web mixing matrix element is zero.}
    \label{fig:C14}
  \end{center}
\end{figure}

A more non-trivial check is provided by the (1,1,3,2,1) web, whose
mixing matrix is presented in eq.~(A.53) of
ref.~\cite{Agarwal:2020nyc}. We have verified that
eq.~(\ref{RDEresfinal}) reproduces all elements of this matrix. As an
example, let us take the source ($D$) and target ($E$) Hasse diagrams
shown in fig.~\ref{fig:C14}. For this web, one has $n_1=2$ and
$n_2=1$, and thus $m=4$. Furthermore, $E$ has $p_1=p_2=1$, given that
there is one gluon on each hub line (branch of the Hasse diagram)
below the connecting gluon $c$. Considering the relative ordering of
vertices in the two diagrams, one finds the colouring inequalities
\begin{equation}
  f(a)<f(c)\leq f(b),\quad f(d)<f(c)
  \label{C14ineq}
\end{equation}
from the first and second lines of the hub respectively. Counting
strict inequalities then gives $d_1^-=d_2^-=1$ and
$d_1^+=d_2^+=0$. One finds that only the $j_2=0$ term survives in
eq.~(\ref{RDEresfinal}), which then reduces to
\begin{equation}
  \sum_{j_1=0}^1\frac{(-1)^{j_1}\binom{1}{j_1}\binom{2-j_1}{1}}
      {(4-j_1)\binom{3-j_1}{1}}=\frac16-\frac16=0.
      \label{C14calc}
\end{equation}
Not only is this answer in agreement with ref.~\cite{Agarwal:2020nyc},
but it also shows how zero entries of the web mixing matrix can occur
through cancellations inherent in the double sum of
eq.~(\ref{RDEresfinal}). We have also verified that
eq.~(\ref{RDEresfinal}) reproduces all elements of the five-loop
mixing matrices for the $(1,1,4,2,1,1)$ and $(1,1,3,3,1,1)$ hub webs,
given in ref.~\cite{Mishra:2023acr} (where they are denoted
$W^{(5)}_6(4,1,2,1,1,1)$ and $W^{(5)}_6(3,1,3,1,1,1)$ respectively).
More generally,
refs.~\cite{Agarwal:2020nyc,Agarwal:2021him,Agarwal:2022wyk,Agarwal:2022xec,Mishra:2023acr,Agarwal:2023yos,Agarwal:2024srg,Danish:2025xyy}
define classes of diagrams known as {\it Cwebs}, containing connected
gluon correlators that go beyond single gluon exchanges. Hub webs fit
into this classification (as a special case of so-called {\it basis
  Cwebs}~\cite{Agarwal:2022wyk}), but we stress that an all-order form
for their mixing matrices has not been previously obtained.

\section{Conclusion}
\label{sec:conclude}

The study of web mixing matrices -- combinatorial structures that
occur in the logarithms of Wilson line amplitudes -- continues to
attract attention. Motivated by this, we have here applied poset
methods developed in
refs.~\cite{Dukes:2016ger,Dukes:2013gea,Dukes:2013wa}, to a particular
family of web diagrams, involving single gluon exchanges with
attachment numbers $(1,1,\ldots,1,n_1+1,n_2+1,1,\ldots 1)$. These have
a central hub of two Wilson lines connected by a single gluon
exchange, where each line in the hub has an additional number of
gluons that connect to distinct Wilson lines. The corresponding poset
(Hasse) diagrams consist of a pair of chains, connected at a single
vertex corresponding to the connecting hub gluon. Calculation of the
web mixing matrix then becomes a colouring problem on posets, which
can be solved explicitly. For a given source diagram $D$ and target
diagram $E$, the method involves formulating a series of inequalities
on the colours assigned to poset vertices, and then counting the
number of solutions of these inequalities. This in turn leads to an
explicit formula for the web mixing matrix elements, given here in
eq.~(\ref{RDEresfinal}). The formula simplifies considerably in
various cases, including for diagonal elements with $D=E$. Another
case is that in which the Hasse diagram for $E$ consists of a single
extended chain. There are two such diagrams in any given web, and the
results overlap with similar results obtained for the
$(1,2,2,\ldots2,1)$ web family analysed in
ref.~\cite{Dukes:2013gea}. We have further cross-checked our results
where they overlap with
e.g. refs.~\cite{Agarwal:2020nyc,Agarwal:2021him,Agarwal:2022wyk,Agarwal:2022xec,Mishra:2023acr,Agarwal:2023yos,Agarwal:2024srg,Danish:2025xyy}. We
note that the methods introduced here will almost certainly generalise
to other types of web, including those with non-trivial higher-point
correlators in addition to single gluon exchanges. It would be
interesting to explore what is possible in future work.

Our results are of interest to researchers working on the application
of combinatorial methods to understand scattering amplitudes. More
generally, we note that they may also be of interdisciplinary
interest, given previous attention from pure
mathematicians~\cite{Dukes:2016ger,Dukes:2013gea}. The web mixing
matrix problem provides a playground to sharpen combinatorial tools
and methods, as well as offering the possibility that counting
problems in fundamental physics may have applications in other fields.


\section*{Acknowledgments}

This work has been supported by the UK Science and Technology
Facilities Council (STFC) Consolidated Grant ST/X00063X/1
``Amplitudes, Strings and Duality”. 

\appendix

\section{Derivation of eq.~(\ref{RDEresfinal})}
\label{app:hubderiv}

In this appendix, we explain how to arrive at the hub web mixing
matrix element of eq.~(\ref{RDEresfinal}), starting with the summation
formula of eq.~(\ref{RDEres}). The first step is to note that the
binomial coefficients in the summand are polynomials in both $N$ and
$t$. However, the summation over $t$ from 1 to $N$ of any power $t^n$
($n\geq 0$) will introduce at least one power of $N$. Thus, one may
set $N=0$ in the binomial coefficients. The second binomial
coefficient on each hub line becomes
\begin{equation}
  \binom{-t+n_i-p_i-d_i^+}{n_i-p_i}=(-1)^{n_i-p_i}
  \binom{t+d_i^+-1}{n_i-p_i},
  \label{binom1}
\end{equation}
where we have used a known upper negation formula to swap $-t$ with
$t$. Use of a Vandermonde identity from eq.~(\ref{vandermonde}) then
allows us to write
\begin{equation}
  \binom{t+d_i^+-1}{n_i-p_i}=\sum_{j_i=0}^{{\rm min}(n_i-p_i,d_i)}
  \binom{d_i}{j_i}\binom{t-d_i^--1}{n_i-p_i-j_i},
  \label{binom2}
\end{equation}
where the ${\rm min}$ function in the upper limit of the sum stems
from the fact that the first binomial coefficient on the right-hand
side is zero for $j_i>d_i$. Substituting this into the formula for
$F_{DE}$ with $N=0$, one may combine binomial coefficients on each hub
line to give a single coefficient involving $t$:
\begin{equation}
  \binom{t+p_i-1-d_i^-}{p_i}\binom{t-d_i^--1}{n_i-p_i-j_i}
  =\binom{n_i-j_i}{p_i}\binom{t+p_i-1-d_i^-}{n_i-j_i},
\label{binom3}
\end{equation}
where the right-hand side can be verified by expanding each binomial
coefficient in terms of factorials. The full result for $R_{DE}$ then
requires the ${\cal O}(N)$ piece of
\begin{align}
  \sum_{t=1}^N \binom{t+p_1-1-d_1^-}{n_1-j_1}
  \binom{t+p_2-1-d_2^-}{n_2-j_2}&=
  (-1)^{n_2-j_2}\sum_{t=1}^N \binom{t+p_1-1-d_1^-}{n_1-j_1}\notag\\
  &\quad\times
  \binom{N-t+n_2-j_2-p_2+d_2^-}{n_2-j_2}\Big|_{{\cal O}(N)}.
  \label{binom4}
\end{align}
Here, we have used the upper negation formula again, and also
introduced $N$ in the upper argument of the second binomial
coefficient on the right-hand side, knowing that any higher powers of
$N$ will be irrelevant for finding the ${\cal O}(N)$
contribution. This then allows one to carry out the sum using a
Vandermonde identity, where care is needed in interpreting non-zero
terms in the sums in eq.(\ref{binom4}). To this end, let us define the
non-negative integers
\begin{equation}
  a=p_1-d_1^-+n_2-j_2-p_2+d_2^-,\quad
  b=n_1-j_1-p_1+d_1^-+p_2-d_2^-
  \label{abdef}
\end{equation}
satisfying
\begin{equation}
  a+b=n_1+n_2-j_1-j_2.
  \label{absum}
\end{equation}
If we then shift variables to
\begin{equation}
  u=t-(n_1-j_1-p_1+d_1^-+1),
  \label{udefapp}
\end{equation}
then the sum on the right-hand side of eq.~(\ref{binom4}) becomes
\begin{align}
  \sum_{u=0}^{N-b-1}\binom{u+n_1-j_1}{n_1-j_1}
  \binom{N-b-1-u+n_2-j_2}{n_2-j_2}
  &=\binom{N-b+n_1+n_2-j_1-j_2}{n_1+n_2-j_1-j_2+1}\notag\\
  &=
  \binom{N+a}{a+b+1},
  \label{binom5}
\end{align}
where we have used eq.~(\ref{vandermonde}). The ${\cal O}(N)$ piece of
this is, using eq.~(\ref{binomid}),
\begin{equation}
  \binom{N+a}{a+b+1}\Big|_{{\cal O}(N)}=\frac{(-1)^b}
        {(a+b+1)\binom{a+b}{b}},
        \label{binom6}
\end{equation}
so that the combination of eq.~(\ref{binom4}) becomes (modifying signs
in the power of $(-1)$ to simplify things)
\begin{align}
  \frac{(-1)^{m-1-j_1-j_2-p_1-p_2-d_1^--d_2^-}}
       {(m-j_1-j_2)\binom{m-1-j_1-j_2}{p_1-d_1^-+n_2-j_2-p_2+d_2^-}}.
       \label{binom7}
\end{align}
Finally, including all prefactors and rearranging, one obtains
eq.~(\ref{RDEresfinal}) as required.


\bibliography{refs}
\end{document}